\documentclass[conference]{IEEEtran}

\IEEEoverridecommandlockouts

\usepackage{stfloats}
\usepackage{graphicx}
\usepackage{amsmath}
\usepackage[justification=centering]{caption}
\usepackage{url}
\usepackage{color}
\def\BibTeX{{\rm B\kern-.05em{\sc i\kern-.025em b}\kern-.08em
    T\kern-.1667em\lower.7ex\hbox{E}\kern-.125emX}}

\usepackage{bbding}
\usepackage{amsthm}

\usepackage{cite}

\usepackage{diagbox}

\begin{document}

\title{Reluplex made more practical: Leaky ReLU}

\author{
\IEEEauthorblockN{
Jin Xu\IEEEauthorrefmark{1},
Zishan Li\IEEEauthorrefmark{1},
Bowen Du\IEEEauthorrefmark{2},
Miaomiao Zhang\IEEEauthorrefmark{1} \IEEEauthorrefmark{4},
Jing Liu\IEEEauthorrefmark{3} \IEEEauthorrefmark{4}
}

\IEEEauthorblockA{\IEEEauthorrefmark{1}School of Software Engineering, Tongji University, Shanghai, China}
\IEEEauthorblockA{\IEEEauthorrefmark{2}Department of Computer Science, University of Warwick, Coventry, United Kingdom}
\IEEEauthorblockA{\IEEEauthorrefmark{3}School of Software Engineering, East China Normal University, Shanghai, China}


\thanks{
\IEEEauthorrefmark{4} Corresponding authors: miaomiao@tongji.edu.cn; jliu@sei.ecnu.edu.cn}
 }

\IEEEoverridecommandlockouts
\IEEEpubid{\makebox[\columnwidth]{978-1-7281-8086-1/20/\$31.00~\copyright2020 IEEE \hfill} \hspace{\columnsep}\makebox[\columnwidth]{ }}

\maketitle
\IEEEpubidadjcol

\begin{abstract}
In recent years, Deep Neural Networks (DNNs) have been experiencing rapid development and have been widely used in various fields. However, while DNNs have shown strong capabilities, their security problems have gradually been exposed.  Therefore, the formal guarantee of neural network output is needed.  Prior to the appearance of the Reluplex algorithm, the verification of DNNs was always a difficult problem.  Reluplex algorithm is specially used to verify DNNs with ReLU activation function.  This is an excellent and effective algorithm, but it cannot verify more activation functions.  ReLU activation function will bring about ``Dead Neuron" problem, and Leaky ReLU activation function can solve this problem, so it is necessary to verify DNNs based on Leaky ReLU activation function.  Therefore, we propose the Leaky-Reluplex algorithm, which is based on the Reluplex algorithm.  Leaky-Reluplex algorithm can verify DNNs based on Leaky ReLU activation function.
\end{abstract}


\section{Introduction}
In recent years, Deep Neural Networks (DNNs) \cite{goodfellow2016deep}\cite{riesenhuber1999hierarchical}  have been experiencing rapid development and have been widely used in various fields. However, while DNNs has shown strong capabilities, their security problems have gradually been exposed.  Christian Szegedy put forward the concept of adversarial example \cite{szegedy2013intriguing} in 2014.  If a slight disturbance is added to a sample, human beings can correctly distinguish the sample, but the neural network will give a wrong classification with high confidence, we will call the sample causing the wrong classification as the adversarial example \cite{szegedy2013intriguing}.  The emergence of adversarial example means that the neural network is not as safe and reliable as we imagined. Using adversarial examples can easily attack an artificial intelligence system, thus it can be seen that the security problem has become an important problem to be solved urgently in the field of artificial intelligence.  Therefore, the formal guarantee of neural network output is needed.

Verification of neural networks is difficult as it is experimentally beyond the reach of general-purpose tools such as linear program (LP) solvers or existing satisfiability modulo theories (SMT) solvers \cite{pulina2012challenging,bastani2016measuring,huang2017safety}.
In 2010, Luca Pulina et al. \cite{pulina2010abstraction} proposed a verification method for the  Multi-layer Perceptron (MLP) \cite{rumelhart1985learning},  and proved that this method can verify the security of multi-layer perceptron in a certain input interval, but it can only process up to 20 hidden nodes \cite{pulina2012challenging}, so it can only be applied to small neural networks and cannot be applied to large deep neural networks. In 2017, Xiaowei Huang et al.  proposed an automated verification framework for detecting the security of deep neural networks, called DLV(Deep Learning Verification) \cite{huang2017safety}. They propose this approach for verifying the local adversarial robustness of DNNs based on a systematic exploration of a region. The verification process is still exponential in the number of features . In the same year, Katz et al propose an algorithm called Reluplex, which is efficient to verify DNNs with ReLU activation functions \cite{katz2017reluplex}. This is achieved by leveraging the piecewise linear nature of ReLU and attempting to gradually satisfy the constraints that they impose as the algorithm searches for a feasible solution. We call the algorithm Reluplex, for “ReLU with Simplex”.  Compared with \cite{huang2017safety} and \cite{pulina2010abstraction} , Reluplex can handle larger deep neural networks and guarantee that there are no irregularities hiding between the discrete points.

 Reluplex is considered to be an efficient technique for verifying properties of DNNs with ReLU activation functions which are one of the most commonly used activation functions. However, ReLU units can be fragile during training and can ``die'' \cite{cui2018modern}. Leaky ReLU functions are proposed as a remedy to the ``Dead Neuron" problem\cite{cs231n}. Since the current Reluplex can only handle verification of DNNs with ReLU functions, we therefore extend the verification process in support of Leaky ReLU functions, which is achieved by designing new derivation rules based on the tool.

So based on the current tool---Reluplex, our contribution can be summarized as follows. We propose Leaky-Reluplex mechanism to verify DNNs with Leaky-ReLU activation function. 

The rest of the paper is organized as follows. We begin with some background on ReLU, Leaky-ReLU activation function and Reluplex in Section 2. The extension of verification of DNNs with Leaky ReLU function is described in Section 3. In Section 4, we give the experimental results and analysis. We conclude the paper in the last section.


\section{Preliminaries}
We first recall some definitions of ReLU, Leaky-ReLU activation function and Reluplex algorithm.

\subsection{ReLU and Leaky-ReLU activation function}
ReLU \cite{nair2010rectified} is the most commonly used activation function in neural networks. Compared with other activation functions, such as sigmoid and tanh, RelU holds a faster convergence rate and calculation speed, because of its linear operation. However, Dead Neuron, caused by ReLU, hurt the performance of the neural network. When the input value is negative, the output of ReLU is always zero and its first derivative is thus zero, which will make neuron unable to update parameters.

To overcome this limitation of the ReLU function, Maas \cite{maas2013rectifier}  introduces a Leaky value in the negative half interval of the ReLU function, called the Leaky ReLU function.

\begin{equation*}
\operatorname{Leaky-ReLU}(x)=\max (kx, x)=\left\{\begin{array}{ll}{x,} & {\text { if } x>0} \\ {kx,} & {\text { if } x \leq 0}\end{array}\right. \begin{array}{ll} \\ \end{array}
\end{equation*}
where $k\in [0,1]$.

\begin{figure}[htpb]
  \centering
  \includegraphics[width=8cm]{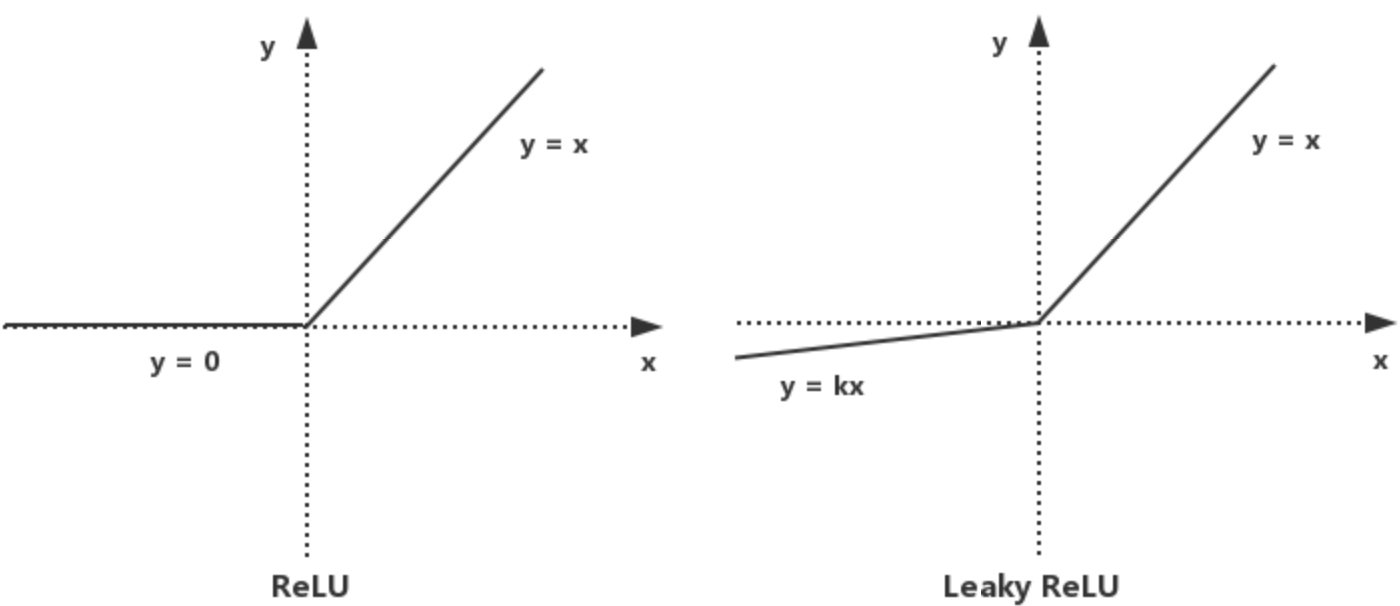}
  \caption{ReLU and Leaky-ReLU, for Leaky-ReLU k is fixed.}
  \label{Figure llrelu}
\end{figure}

The Leaky ReLU function with leak correction is a variant of the classical ReLU activation function. The output of the function has a small slope to the negative input. Since the derivative is always not zero, this can reduce the occurrence of silent neurons, allow gradient-based learning (although it will be slow), and solve the problem that neurons fail to learn after the ReLU function enters the negative interval.

Kaiming He \cite{he2015delving} pointed out that experiments in \cite{maas2013rectifier} show that Leaky ReLU has negligible impact on accuracy compared with ReLU. But, Xu suggest that the most popular activation function ReLU is not the end of story: Leaky ReLU consistently outperform the original ReLU. Even though the reasons of their superior performances still lack rigorous justification from theoretic aspect \cite{Bing2015Empirical}, in some cases we do need to use Leaky ReLU.

In other words, the Leaky ReLU activation function performs well, but its effect is not very stable. Compared with ReLU, under what conditions, which one has better performance and effect remains to be discussed. However it is known that in some cases, especially when the learning rate is set so high that ``Dead Neuron" problem is unavoidable ,   Leaky ReLU can be utilized to solve this problem \cite{cui2018modern}.

\subsection{Reluplex Algorithm}
Reluplex is an efficient SMT solver for verifying DNNs. The name means ``ReLU with Simplex'', it is based on the Simplex algorithm\cite{Vanderbei1998Linear}\cite{dantzig2016linear}, and extended to handle the ReLU activation function. DNNs and their properties can be directly encoded as conjunctions of linear formulas and ReLU functions. So when we use Reluplex to verify a property of DNNs, in fact, it is to determine whether there is a set of assignments of variables that satisfies specific linear constraints, ReLU constraints, upper bound and lower bound constraints of variables.

Before Reluplex appeared, there were also some generic SMT solvers\cite{deters2014tour, bozzano2005incremental, de2008z3} trying to solve the verification problem of DNNs with ReLU activation function. The basic approach is to split a ReLU constraint into two sub-problems according to the piecewise function, and use two different states $Active$ and $Inactive$ to represent the two sub-problems. So a ReLU constraint can be defined as follows:

\begin{equation*}
\operatorname{ReLU}(x)=\max (0, x)=\left\{\begin{array}{ll}{x,} & {\text { if } x>0} \\ {0,} & {\text { if } x \leq 0}\end{array}\right. \begin{array}{ll}{\textit { (Active state } )} \\ {\textit { (Inactive state } )} \end{array}
\end{equation*}

When $x>0$ and $f(x)=x$, the ReLU constraint is in $Active$ state. When $x<0$ and $f(x)=0$, the ReLU constraint is in $Inactive$ state. So a ReLU constraint can be expressed as a disjunction: $Active \vee Inactive$. If one of the states is satisfied, we can say that the ReLU constraint is satisfied.

For a DNN, there may be hundreds of ReLU constraints. These ReLU constraints need to be satisfied at the same time. We can express this condition as $ReLU_1 \land ReLU_2 \land\cdot\cdot\cdot\land ReLU_n$ in a conjunction. In this way, a DNN can be encoded as a CNF formula\cite{pfahringer2017conjunctive} \cite{ansotegui2005mapping}, and then solved by generic SMT solvers\cite{deters2014tour, bozzano2005incremental, de2008z3}.

This method is feasible in theory, but there are serious performance problems in practice. In the worst case, for every $n$ nodes added, SMT solver needs to traverse \(2^{n}\) states more, and the complexity increases exponentially, which is easy to reach the performance bottleneck.

The overall solution idea of Reluplex algorithm is consistent with the above method. A DNN will also be encoded into a CNF formula and solved by SMT solver. However, in details, Reluplex proposes its own optimization algorithm to solve the performance bottleneck problem.

The major optimization idea of Reluplex lies in ``lazy handling'' of ReLU constraints. Reluplex will not actively traverse and split the state of ReLU constraints. Instead, it will first use Simplex algorithm\cite{Vanderbei1998Linear} to deal with linear problems. In this process, according to the bound derivation rules in Reluplex, it will tighten the upper bounds and lower bounds of variables in the networks.
ReLU variables are the two variables in a ReLU constraint $x^f=max(0, x^b)$, such as $x^f$ and $x^b$. If the lower bound of a ReLU variable $x^f$ or $x^b$ is found to be greater than 0, the corresponding ReLU constraint is fixed to the $Active$ state. If the upper bound of the ReLU variable $x^b$ is found to be less than 0, the corresponding ReLU constraint is fixed to the $Inactive$ state. In this way, a ReLU constraint can be eliminated without splitting, which greatly reduce the number of ReLU constraints that need to be traversed and splitted, thus improve the efficiency of the algorithm significantly.
The details  that are crucial to performance and scalability, such as the use of floating-point arithmetic, bound derivation for ReLU variables, and conflict analysis, are discussed in \cite{katz2017reluplex}. The success in verifying properties of the ACAS Xu networks \cite{julian2018deep} indicates that the technique holds  potential for verifying real-world DNNs.


\section{From ReLU to Leaky ReLU}
Our attempt is to extend Reluplex with Leaky ReLU to tackle rich DNNs.  As a consequence, DNNs are verified extended with Leaky-ReLU activation functions.
Using two main changes. First, when the Leaky ReLU pair is broken, the fixing derivation rules need to be modified and expanded accordingly. Second, the operations should be changed when the state of Leaky ReLU constraint can be fixed to $Active$ or $Inactive$ according to the upper and lower bounds.
Before introducing the concrete modification, we first recall some derivation rules in Reluplex \cite{katz2017reluplex}.

\subsection{The derivation rules to fix broken ReLU pairs}
In Reluplex, variable $x_b$ is used to denote the connection information of a node from the preceding layer,  $x^f$ is the connection information of the following layers and $<x_b,x_f>$ is called a ReLU pair. A ReLU pair can unavoidably be broken, which means that their assignments do not satisfy the ReLU constraint  $x^f=\max(0, x^b)$. The derivation rules to fix the broken ReLU pairs in Reluplex are given as follows:

\begin{scriptsize}
{\setlength\abovedisplayskip{8pt}
 \setlength\belowdisplayskip{11pt}
\begin{equation*}
    Update_{b} : \frac{x_{i} \notin B,<x_{i}, x_{j}>\in R, \alpha\left(x_{j}\right) \neq \max \left(0, \alpha\left(x_{i}\right)\right), \alpha\left(x_{j}\right) \geq 0}{\alpha :=u p d a t e\left(\alpha, x_{i}, \alpha\left(x_{j}\right)-\alpha\left(x_{i}\right)\right)}
\end{equation*}
}
\end{scriptsize}
\begin{scriptsize}
{\setlength\abovedisplayskip{8pt}
 \setlength\belowdisplayskip{8pt}
\begin{equation*}
Update_{f} : \frac{x_{j} \notin B,<x_{i}, x_{j}>\in R, \alpha\left(x_{j}\right) \neq \max \left(0, \alpha\left(x_{i}\right)\right)}{\alpha :=u p d a t e\left(\alpha, x_{j}, \max \left(0, \alpha\left(x_{i}\right)\right)-\alpha\left(x_{j}\right)\right)}
\end{equation*}
}
\end{scriptsize}
where $x_i$ and $x_j$ are non-basic variables \cite{Vanderbei1998Linear}, \(\alpha(x_i)\) is the assignment of variable \(x_i\), $<x_i,x_j>$ is a ReLU pair, $R$ is a set of ReLU pairs, $B$ is a set of basic variables \cite{Vanderbei1998Linear}.

In general, $Update_{b}$ is used to update the assignment of  $x^b$ (in this rule, $x^b$ corresponds to $x_i$). When a ReLU pair is broken, calculate the difference value between $x_i$ and $x_j$, and then add the value to $x_i$, to make $\alpha(x_i)=\alpha(x_j)$.
$Update_{f}$ is used to update the assignment of $x^f$ (in this rule, $x^f$ corresponds to $x_j$). Still, in order to fix the broken ReLU pair$<x_i,x_j>$, calculate the difference value between $max(0,\alpha(x_i))$ and $\alpha(x_j)$, and then add the value to $x_j$, to make $x_i$ and $x_j$ satisfy ReLU constraint.

If all ReLU pairs satisfy the ReLU constraints and all variables satisfy bound constraints,  the derivation is said to be successful.


\subsection{New derivation rules to fix broken Leaky ReLU pairs}

Since we  replace  ReLU with Leaky ReLU, obviously Leaky ReLU pairs can be broken.
It is needed to redesign the corresponding derivation rules.
We extend four rules as follows to handle broken Leaky ReLU pairs, that is, $L-Update_{b 1}$, $L-Update_{b 2}$, $L-Update_{f}$ and $L-ReluSuccess$.

\begin{scriptsize}
\begin{flushleft}
$\operatorname{L-Update}_{b 1}$:
\end{flushleft}
{\setlength\abovedisplayskip{3pt}
 \setlength\belowdisplayskip{1pt}
\begin{equation*}
\begin{aligned}
\frac{x_{i} \notin B,<x_{i}, x_{j}>\in R, \alpha\left(x_{j}\right) \neq \max \left(k \cdot \alpha\left(x_{i}\right), \alpha\left(x_{i}\right)\right), \alpha\left(x_{j}\right) \geq 0}{\alpha :=u p d a t e\left(\alpha, x_{i}, \alpha\left(x_{j}\right)-\alpha\left(x_{i}\right)\right)}
\end{aligned}
\end{equation*}
}
\end{scriptsize}
\begin{scriptsize}
\begin{flushleft}
$\operatorname{L-Update_{b 2}}$ :
\end{flushleft}
{\setlength\abovedisplayskip{3pt}
 \setlength\belowdisplayskip{1pt}
\begin{equation*}
\begin{aligned}
 \frac{x_{i} \notin B,<x_{i}, x_{j}>\in R, \alpha\left(x_{j}\right) \neq \max \left(k \cdot \alpha\left(x_{i}\right), \alpha\left(x_{i}\right)\right), \alpha\left(x_{j}\right)<0}{\alpha :=u p d a t e\left(\alpha, x_{i},(1 / k) \cdot \alpha\left(x_{j}\right)-\alpha\left(x_{i}\right)\right)}
\end{aligned}
\end{equation*}
}
\end{scriptsize}
\begin{scriptsize}
\begin{flushleft}
$\operatorname{L-Update}_{f}$ :
\end{flushleft}
{\setlength\abovedisplayskip{3pt}
 \setlength\belowdisplayskip{1pt}
\begin{equation*}
\begin{aligned}
\frac{x_{j} \notin B,<x_{i}, x_{j}>\in R, \alpha\left(x_{j}\right) \neq \max \left(k \cdot \alpha\left(x_{i}\right), \alpha\left(x_{i}\right)\right)}{\alpha :=u p d a t e\left(\alpha, x_{j}, \max \left(k \cdot \alpha\left(x_{i}\right), \alpha\left(x_{i}\right)\right)-\alpha\left(x_{j}\right)\right)}
\end{aligned}
\end{equation*}
}
\end{scriptsize}
\begin{scriptsize}
\begin{flushleft}
$\operatorname{L-ReluSuccess}$:
\end{flushleft}
\end{scriptsize}
\begin{tiny}
{\setlength\abovedisplayskip{3pt}
 \setlength\belowdisplayskip{1pt}
\begin{equation*}
\begin{aligned}
\frac{\forall x \in X, l(x) \leq \alpha(x) \leq u(x), \forall<x^{b}, x^{f}>\in R, \alpha\left(x^{f}\right)=\max \left(k \cdot \alpha\left(x^{b}\right), \alpha\left(x^{b}\right)\right)}{S A T}
\end{aligned}
\end{equation*}
}
\end{tiny}

$L-Update_{b1}$ is modified based on  $Update_{b}$. Since non-linear constraint has been changed, when a pair $<x_i,x_j>$ is broken, it is necessary to replace the ReLU function $max(0,\alpha(x_i))$ with the Leaky ReLU function $max(k\cdot\alpha(x_i),\alpha(x_i))$.

$L-Update_{b2}$ is a new design to deal with the case when
$\alpha(x_j)\le 0$. It can be regarded as a supplement rule to $L-Update_{b1}$. Since $L-Update_{b1}$ can only be called when $x_j$ is greater than or equal to 0, it is possbile that $x_j$ has a value less than 0.  That is, if $\alpha(x_{j}) \neq \max (k \cdot \alpha(x_{i}), \alpha(x_{i}))\wedge$$\alpha(x_{j})<0$, update the assignment of $x_i$ with $\alpha(x_{i})=\alpha(x_{i})+[(1 / k) \cdot \alpha(x_{j})-\alpha(x_{i})]=(1 / k) \cdot \alpha(x_{j})$.

$L-Update_{f}$ and $L-ReluSuccess$ are modified accordingly. The ReLU function $max(0,\alpha(x_i))$ in the original rules has been modified to Leaky ReLU function  $max(k\cdot\alpha(x_i),\alpha(x_i))$.

Therefore, using the extended derivation rules specified above, the broken Leaky ReLU pairs can be fixed.

\subsection{New method to eliminate Leaky ReLU pairs}
The modification and extension of derivation rules are only part of the work in Leaky-Reluplex. In addition, an important detail is not reflected in the derivation rules. Reluplex will tighten the upper bounds and lower bounds of ReLU variables to directly eliminate the ReLU pairs, and let the ReLU constraints fix at $Active$ or $Inactive$ state. For a ReLU pair $<x^b,x^f>$, it satisfy $x^f=ReLU(x^b)$. If the lower bound of $x^b$ or $x^f$ is strictly positive, it means that in any feasible solution this ReLU constraint will be fixed at $Active$ state. Similarly, if the upper bound of $x^b$ is negative, it implies $Inactive$ state. When the state of a ReLU constraint is fixed, it can be eliminated, and there is no need to traverse and split it again. This is an efficient way to significantly reduce the number of constraints that need to be splitted. In order to inherit this efficient algorithm idea, we also propose some derivation methods in Leaky-Reluplex to eliminate the Leaky ReLU pairs as far as possible.

\subsubsection{Fixed at the $Active$ state}

From the definition of Leaky ReLU function, we can know that if the lower bound of $x^b$ or $x^f$ is positive, then the state of this Leaky ReLU pair is $Active$. In this state, the assignments of $x^b$ and $x^f$ are always equal and the lower bounds should always be equal, too. Therefore, what we need to do is to update the lower bounds of $x^b$ and $x^f$, and make sure they are equal. Then update the assignments of $x^b$ and $x^f$ to be identical. At this point,  the Leaky ReLU pair can be eliminated. In fact, it is not difficult to find that this situation in Leaky ReLU is the same with ReLU.

\subsubsection{Fixed at the $Inactive$ state}

According to the characteristics of Leaky ReLU function, both $x^b$ and $x^f$ can be negative. When one of them is negative, it implies $Inactive$ state, and  the Leaky ReLU constraints can be eliminated. This is different from the ReLU constraints, which only $x^b$ can be negative. So in Leaky-Reluplex, when one of the Leaky ReLU variables is negative, it needs to be classified and discussed according to the type of variables.

\begin{itemize}
  \item
  If the current variable is \(x^{f}\), the new upper bound is a negative number \(\beta\), we can deduce that this Leaky ReLU constraint is $Inactive$ state. Then the assignments and upper bounds of $x^f$ and $x^b$ should satisfy the linear constraint $x^f=k \cdot x^b$. We need three steps to eliminate this Leaky ReLU pair.

  \quad First, assuming that \(u(x)\) represents the upper bound of $x$, we respectively update the upper bounds of  $x^f$ and $x^b$  to be: \(u\left(x^{f}\right)=\beta\) and \(u\left(x^{b}\right)=(1 / k) \cdot \beta\).

  \quad Second, in order to ensure that this linear constraint will not be changed in the subsequent derivation, we need to  replace all the variables $x^f$ appeared in the $tableau$ $T$ with $k \cdot x^b$, and then add a new equation $x^f=k \cdot x^b$ into the $tableau$ $T$. ($tableau$ is a table which records all linear constraints in Leaky-Reluplex. For a detailed introduction to $tableau$, see \cite{katz2017reluplex} or \cite{Vanderbei1998Linear}).

  \quad Third, assuming that $\alpha(x)$ represents the assignment of $x$, we keep $\alpha(x^f)$ unchanged, update the assignment of $x^b$ to be $\alpha(x^b)=(1/k) \cdot \alpha(x^f)$. So that $x^f$ and $x^b$ satisfy the required linear constraint. And then according to the new assignment of $x^b$, update the assignments of other variables which have equation relation with $x^b$ in the $tableau$ $T$. Only in this way can we ensure the correctness of the assignments  and corresponding  constraints in the $tableau$ $T$.

  \quad The above measures ensure that if a Leaky ReLU constraint is fixed at $Inactive$ state, then in the subsequent derivation, no matter how the assignments of $x^f$ and $x^b$ change, they will keep the linear constraint $x^f=k \cdot x^b$ all the time.

  \item
  If the current variable is \(x^{b}\), based on the above analysis, we update the assignment of \(x^{f}\) and \(x^{b}\) to satisfy the equation \(\alpha\left(x^{f}\right)=k \cdot \alpha\left(x^{b}\right)\). And then respectively update the upper bounds of \(x^{f}\) and \(x^{b}\) to be \(u\left(x^{f}\right)=k \cdot \beta\) and \(u\left(x^{b}\right)=\beta\).
\end{itemize}

Through the above theoretical analysis, the Leaky-Reluplex algorithm proposed by us can already be used to verify DNNs with Leaky ReLU activation function. The main algorithm framework of Leaky-Reluplex is based on Reluplex. So the main idea of the two algorithms is the same. Only when dealing with non-linear constraints, different derivation rules and operations are adopted for different activation functions. In addition, since the original algorithm Reluplex has been proved to be sound and complete, the modifications made by Leaky-Reluplex have not changed this feature.  The proof of the soundness and completeness of  Leaky-Reluplex is given in APPENDIX A, based on the proof process in \cite{katz2017reluplex}. The verification experiment of Leaky-Reluplex will be described in next chapter detailedly.


\section{Experimental Results}


Our experiments are conducted on a computer with Inter(R) i5-8250U CPU@1.60GHz with 8GB RAM. The purpose of the experiment is to verify the correctness of the Leaky-Reluplex algorithm and to prove that the  improvements and effectiveness of our extensions. There are two steps in this expriment. The first step is to train a DNN with Leaky ReLU activation function and the next one is to use the Leaky-Reluplex to verify the adversarial robustness of the DNN. 


\subsection{Training DNNs with Leaky ReLU activation function}
The published Cardiotocography data set\cite{cardiotocography} is employed as our experimental data, which is a data set that records the health status of the fetus, with a total of 2126 samples, and each sample containing 23 attributes. We selected 18 of them as characteristic variables for training, and took the health status of the fetus as the classification target. According to different health status, the fetus can be divided into three categories: normal, suspect and pathologic.

Before training, we normalised the attribute data of different sizes into standard data within \([-1,1]\).  In the training stage, we set up a fully connected neural network with the structure of ``18-36-36-3". Leaky ReLU is used as activation function, and the $k$ value of Leaky ReLU is set to 0.1. 80\% of the samples are randomly selected as training set,  and the remaining 20\% are used for testing. The batch size is 24 and the epoch is 50.  After the training, the test loss is 0.1827 and the test accuracy is 92.02\%.

\subsection{Leaky-Reluplex verifies the adversarial robustness of DNNs}

After the training stage, the Leaky-Reluplex is used to verify the adversarial robustness of DNNs. We respectively extract three correctly classified samples from normal, suspect and pathologic samples, and use these samples as test data to verify the robustness of the DNN model. The smaller perturbation neighborhoods are set up for each classification initially, and the robustness of the DNN model can be observed with the different settings of the neighborhoods. The detailed steps of verification are as follows:

\begin{itemize}
	\item Step 1. The parameters of each layer are extracted from the trained DNNs, and then encoded into Leaky-Reluplex.

    \item Step 2. The selected samples are normalized, and then input  into Leaky-Reluplex respectively.

    \item Step 3. The perturbation neighborhood is set as: $\delta=0.01$ to indicate that the value of each variable can perturbed up and down by at most 1\%.

    \item Step 4. The Leaky-Reluplex is applied to verify. Nine selected samples need to be verified nine times to finish a round of verification. The value of $\delta$ is changed and the next round of verification will start. The value of $\delta$ is set to increase by 0.005 per round until $\delta=0.035$, a total of six rounds of verification are carried out.

\end{itemize}

The verification results are shown in Table \ref{Verification results of the adversarial robustness of the three normal class samples}  -- Table \ref{Verification results of the adversarial robustness of the three pathological samples}. The symbol ``$\surd$'' indicates that there is no adversarial example in the corresponding perturbation neighborhood and the adversarial robustness is satisfied. ``Fail'' indicates that there is at least one adversarial example in the corresponding perturbation neighborhood, and the adversarial robustness is not satisfied.

According to Table \ref{Verification results of the adversarial robustness of the three normal class samples}, when the perturbation neighborhood of normal sample A1 is less than 0.025, the classification of all data in this range are identical to the central point A1 can be ensured, but when the perturbation neighborhood increases to 0.03, there are adversarial examples which have different classification with A1. For the sample A1, $\delta=0.025$ is a safe area in which the adversarial robustness is satisfied. Once exceeding this area, the adversarial robustness can not be guaranteed.
\begin{table}[htpb]
\centering
\caption{Verification results of three normal samples}
\label{Verification results of the adversarial robustness of the three normal class samples}
\resizebox{88mm}{7mm}{
\begin{tabular}{|c|c|c|c|c|c|c|}
\hline
perturbation neighborhood $\delta$ & 0.01    & 0.015   & 0.02    & 0.025   & 0.03    & 0.035 \\ \hline
normal sample A1            & $\surd$ & $\surd$ & $\surd$ & $\surd$ & Fail    & Fail  \\ \hline
normal sample A2            & $\surd$ & $\surd$ & $\surd$ & $\surd$ & $\surd$ & Fail  \\ \hline
normal sample A3            & $\surd$ & $\surd$ & $\surd$ & $\surd$ & $\surd$ & Fail  \\ \hline
\end{tabular}}
\end{table}

\begin{table}[htpb]
\centering
\caption{Verification results of three suspect samples}
\label{Verification results of the adversarial robustness of the three suspect samples}
\resizebox{88mm}{7mm}{
\begin{tabular}{|c|c|c|c|c|c|c|}
\hline
perturbation neighborhood $\delta$ & 0.01    & 0.015   & 0.02    & 0.025   & 0.03    & 0.035 \\ \hline
suspect sample B1                & $\surd$ & $\surd$ & Fail    & Fail    & Fail    & Fail  \\ \hline
suspect sample B2                & $\surd$ & $\surd$ & $\surd$ & $\surd$ & $\surd$ & Fail  \\ \hline
suspect sample B3                & $\surd$ & $\surd$ & $\surd$ & $\surd$ & $\surd$ & Fail  \\ \hline
\end{tabular}}
\end{table}

\begin{table}[htpb]
\centering
\caption{Verification results of three pathological samples}
\label{Verification results of the adversarial robustness of the three pathological samples}
\resizebox{88mm}{7mm}{
\begin{tabular}{|c|c|c|c|c|c|c|}
\hline
perturbation neighborhood $\delta$ & 0.01    & 0.015   & 0.02    & 0.025   & 0.03 & 0.035 \\ \hline
pathological sample C1           & $\surd$ & $\surd$ & $\surd$ & $\surd$ & Fail & Fail  \\ \hline
pathological sample C2           & $\surd$ & Fail    & Fail    & Fail    & Fail & Fail  \\ \hline
pathological sample C3           & $\surd$ & Fail    & Fail    & Fail    & Fail & Fail  \\ \hline
\end{tabular}}
\end{table}

Table \ref{Verification results of the adversarial robustness of the three normal class samples}  -- Table \ref{Verification results of the adversarial robustness of the three pathological samples} illustrate that even for the samples with the same classification, different sample individuals have different safe areas. Such as the two samples with the normal class, the safe area of A1 is 0.025, but the safe area of A2 is 0.03. And for the samples with suspect class, the safe area of B1 is 0.015, the safe area of B2 is 0.03.

Based on the expriment, the Leaky-Reluplex algorithm is used to verify the adversarial robustness of DNN with Leaky ReLU activation function. It shows that our extension of Reluplex works well. When the adversarial robustness is not satisfied, Leaky-Reluplex will return an adversarial example.

\section{Conclusion}
In this paper, we extend the Reluplex algorithm. The derivation rules are modified to fit the operation of Leaky ReLU, so that the Leaky-Reluplex algorithm is able to verify the DNNs with both ReLU and Leaky ReLU activation function.  A lot of experiments are conducted to evaluate the validity of this  extension. The results of a serial of experiments show that the Leaky-Reluplex algorithm is able to find the counter-examples for the DNNs with the Leaky ReLU.

There are still some further work needed to be done. First of all, this paper proposes the Leaky-Reluplex algorithm, which can verify DNNs with Leaky ReLU as the activation function, but many other activation functions are not supported, which limits the application scope of the verification algorithm.  Secondly, because there are some loops in the Recurrent Neural Networks (RNNs), neither the original Reluplex nor Leaky-Reluplex algorithm can verify RNNs, so the verification of RNNs can be completed in future work.

%
%

\section*{Acknowledgment}
 We acknowledge the support of NSFC 61972284 and NSFC 61972150.
 
\bibliographystyle{IEEEtran}
\bibliography{reference}

\begin{thebibliography}{10}
\providecommand{\url}[1]{#1}
\csname url@samestyle\endcsname
\providecommand{\newblock}{\relax}
\providecommand{\bibinfo}[2]{#2}
\providecommand{\BIBentrySTDinterwordspacing}{\spaceskip=0pt\relax}
\providecommand{\BIBentryALTinterwordstretchfactor}{4}
\providecommand{\BIBentryALTinterwordspacing}{\spaceskip=\fontdimen2\font plus
\BIBentryALTinterwordstretchfactor\fontdimen3\font minus
  \fontdimen4\font\relax}
\providecommand{\BIBforeignlanguage}[2]{{%
\expandafter\ifx\csname l@#1\endcsname\relax
\typeout{** WARNING: IEEEtran.bst: No hyphenation pattern has been}%
\typeout{** loaded for the language `#1'. Using the pattern for}%
\typeout{** the default language instead.}%
\else
\language=\csname l@#1\endcsname
\fi
#2}}
\providecommand{\BIBdecl}{\relax}
\BIBdecl

\bibitem{goodfellow2016deep}
I.~Goodfellow, Y.~Bengio, and A.~Courville, \emph{Deep learning}.\hskip 1em
  plus 0.5em minus 0.4em\relax MIT press, 2016.

\bibitem{riesenhuber1999hierarchical}
M.~Riesenhuber and T.~Poggio, ``Hierarchical models of object recognition in
  cortex,'' \emph{Nature neuroscience}, vol.~2, no.~11, p. 1019, 1999.

\bibitem{szegedy2013intriguing}
C.~Szegedy, W.~Zaremba, I.~Sutskever, J.~Bruna, D.~Erhan, I.~Goodfellow, and
  R.~Fergus, ``Intriguing properties of neural networks,'' \emph{arXiv preprint
  arXiv:1312.6199}, 2013.

\bibitem{pulina2012challenging}
L.~Pulina and A.~Tacchella, ``Challenging smt solvers to verify neural
  networks,'' \emph{Ai Communications}, vol.~25, no.~2, pp. 117--135, 2012.

\bibitem{bastani2016measuring}
O.~Bastani, Y.~Ioannou, L.~Lampropoulos, D.~Vytiniotis, A.~Nori, and
  A.~Criminisi, ``Measuring neural net robustness with constraints,'' in
  \emph{Advances in neural information processing systems}, 2016, pp.
  2613--2621.

\bibitem{huang2017safety}
X.~Huang, M.~Kwiatkowska, S.~Wang, and M.~Wu, ``Safety verification of deep
  neural networks,'' in \emph{International Conference on Computer Aided
  Verification}.\hskip 1em plus 0.5em minus 0.4em\relax Springer, 2017, pp.
  3--29.

\bibitem{pulina2010abstraction}
L.~Pulina and A.~Tacchella, ``An abstraction-refinement approach to
  verification of artificial neural networks,'' in \emph{International
  Conference on Computer Aided Verification}.\hskip 1em plus 0.5em minus
  0.4em\relax Springer, 2010, pp. 243--257.

\bibitem{rumelhart1985learning}
D.~E. Rumelhart, G.~E. Hinton, and R.~J. Williams, ``Learning internal
  representations by error propagation,'' California Univ San Diego La Jolla
  Inst for Cognitive Science, Tech. Rep., 1985.

\bibitem{katz2017reluplex}
G.~Katz, C.~Barrett, D.~L. Dill, K.~Julian, and M.~J. Kochenderfer, ``Reluplex:
  An efficient smt solver for verifying deep neural networks,'' in
  \emph{International Conference on Computer Aided Verification}.\hskip 1em
  plus 0.5em minus 0.4em\relax Springer, 2017, pp. 97--117.

\bibitem{cui2018modern}
C.~Cui and T.~Fearn, ``Modern practical convolutional neural networks for
  multivariate regression: Applications to nir calibration,''
  \emph{Chemometrics and Intelligent Laboratory Systems}, vol. 182, pp. 9--20,
  2018.

\bibitem{cs231n}
\url{http://cs231n.github.io/neural-networks-1/#actfun}.

\bibitem{nair2010rectified}
V.~Nair and G.~E. Hinton, ``Rectified linear units improve restricted boltzmann
  machines,'' in \emph{Proceedings of the 27th international conference on
  machine learning (ICML-10)}, 2010, pp. 807--814.

\bibitem{maas2013rectifier}
A.~L. Maas, A.~Y. Hannun, and A.~Y. Ng, ``Rectifier nonlinearities improve
  neural network acoustic models,'' in \emph{Proc. icml}, vol.~30, no.~1, 2013,
  p.~3.

\bibitem{he2015delving}
K.~He, X.~Zhang, S.~Ren, and J.~Sun, ``Delving deep into rectifiers: Surpassing
  human-level performance on imagenet classification,'' in \emph{Proceedings of
  the IEEE international conference on computer vision}, 2015, pp. 1026--1034.

\bibitem{Bing2015Empirical}
X.~Bing, N.~Wang, T.~Chen, and L.~Mu, ``Empirical evaluation of rectified
  activations in convolutional network,'' \emph{Computer Science}, 2015.

\bibitem{Vanderbei1998Linear}
R.~J. Vanderbei, ``Linear programming: Foundations and extensions,''
  \emph{Journal of the Operational Research Society}, vol.~49, no.~1, pp.
  94--94, 1998.

\bibitem{dantzig2016linear}
G.~Dantzig, \emph{Linear programming and extensions}.\hskip 1em plus 0.5em
  minus 0.4em\relax Princeton university press, 2016.

\bibitem{deters2014tour}
M.~Deters, A.~Reynolds, T.~King, C.~Barrett, and C.~Tinelli, ``A tour of cvc4:
  how it works, and how to use it,'' in \emph{2014 Formal Methods in
  Computer-Aided Design (FMCAD)}.\hskip 1em plus 0.5em minus 0.4em\relax IEEE,
  2014, pp. 7--7.

\bibitem{bozzano2005incremental}
M.~Bozzano, R.~Bruttomesso, A.~Cimatti, T.~Junttila, P.~Van~Rossum, S.~Schulz,
  and R.~Sebastiani, ``An incremental and layered procedure for the
  satisfiability of linear arithmetic logic,'' in \emph{International
  Conference on Tools and Algorithms for the Construction and Analysis of
  Systems}.\hskip 1em plus 0.5em minus 0.4em\relax Springer, 2005, pp.
  317--333.

\bibitem{de2008z3}
L.~De~Moura and N.~Bj{\o}rner, ``Z3: An efficient smt solver,'' in
  \emph{International conference on Tools and Algorithms for the Construction
  and Analysis of Systems}.\hskip 1em plus 0.5em minus 0.4em\relax Springer,
  2008, pp. 337--340.

\bibitem{pfahringer2017conjunctive}
B.~Pfahringer, ``Conjunctive normal form,'' \emph{Encyclopedia of Machine
  Learning and Data Mining}, pp. 260--261, 2017.

\bibitem{ansotegui2005mapping}
C.~Ans{\'o}tegui and F.~Many{\`a}, ``Mapping many-valued cnf formulas to
  boolean cnf formulas,'' in \emph{35th International Symposium on
  Multiple-Valued Logic (ISMVL'05)}.\hskip 1em plus 0.5em minus 0.4em\relax
  IEEE, 2005, pp. 290--295.

\bibitem{julian2018deep}
K.~D. Julian, M.~J. Kochenderfer, and M.~P. Owen, ``Deep neural network
  compression for aircraft collision avoidance systems,'' \emph{Journal of
  Guidance, Control, and Dynamics}, vol.~42, no.~3, pp. 598--608, 2018.

\bibitem{cardiotocography}
\url{http://archive.ics.uci.edu/ml/datasets/Cardiotocography}.

\end{thebibliography}

\appendices
      \section{Proof of the soundness and completeness of the Leaky-Reluplex algorithm}

      The  Leaky-Reluplex  algorithm  is  based  on  the  Reluplex  algorithm. The  original  \(Update_{b}\),   \(Update_{f}\),   and  \(ReluSuccess\) rules  are  changed  to  \(L-U p d a t e_{b 1}\), \(L-Update_{f}\),  and \(L-Relusuccess\) respectively.  In  addition, the \(L-U p d a t e_{b 2}\) rule  is  added.  The  remaining  derivation  rules  remain unchanged.  In  paper \cite{katz2017reluplex},  Guy  Katz  has  proved  the soundness  and  completeness  of  the  Reluplex  algorithm.  This  paper  will analyze  the  similarities  and  differences  between  Leaky-Reluplex  and Reluplex  based  on  the  existing  proof  process,  and  show  soundness  and  completeness of Leaky- Reluplex.

      \subsection{Important concepts}

(1)	The data tuple \(\left\langle\mathcal B, T, l, u, \alpha, R\right\rangle\): records the current value of each data in the Reluplex algorithm derivation process. Here, \(\mathcal{B}\) represents the set of underlying  variables,  \(T\)  represents  a  simplex table, and \(l\) represents the lower bound of the variable, \(u\) represents  the  upper  bound  of  the  variable,  \(\alpha\) represents  the  assignment of the variable, and \(R\) represents the set of ReLU constraints.

(2)	Derivation tree \(D_{i}\): There is only one initial node \(s_{0}\) on the initial derivation tree \(D_{0}\), and \(s_{0}=\left\langle\mathcal{B}_{0}, T_{0}, l_{0}, u_{0}, \alpha_{0}, R_{0}\right\rangle .\) As the derivation  proceeds, the derivation of the tree \(D_{i}\) is converted to \(D_{i + 1}\), and a leaf node \(s\) will be added to \(D_{i + 1}\).

(3)	Derivation process \(P\): indicates the derivation process of the algorithm, consisting of a series of derivation trees \(D_{0}\), \(D_{1}\), ..., \(D_{n}\).

(4)	Refutation: If the derivation process \(P\) is the last derivation tree \(D_{n}\), all leaf nodes are UNSAT, then the derivation process is called a refutation.

(5)	Witness:  If  at  least  one  leaf  node  is  SAT  on  the  last derivation tree \(D_{n}\)  of the derivation process \(P\), the derivation process \(P\) is called a witness.

(6)	Property to be verified \(\phi\): indicates the neural network property to be verified. If   the   initial   node   \(s_{0}\)   in   \(D_{0}\)  is   initialized according  to    property  \(\phi\),  a  series  of  derivation  trees  \(D_{0}\),  \(D_{1}\),  ...,\(D_{n}\) derived from \(D_{0}\) as the starting point are called the derivation process \(P\) of  property \(\phi\).

(7)	Soundness:  A calculus is sound if, whenever a derivation \(D\) from $\phi$ 
is either a refutation or a witness, \(\phi\) is correspondingly unsatisable or satisable, respectively \cite{katz2017reluplex}.

(8)	Completeness: A calculus is complete
if there always exists either a refutation or a witness starting from any 
$\phi$ \cite{katz2017reluplex}.

\newtheorem{lemma}{Lemma}
\begin{lemma}
Let \(\mathcal{D}\) denote a derivation starting from a derivation tree \(D_{0}\) with
a single node \(s_{0}=\left\langle\mathcal{B}_{0}, T_{0}, l_{0}, u_{0}, \alpha_{0}, R_{0}\right\rangle .\) Then, for every derivation tree \( D_{i}\)
appearing in \(\mathcal{D},\) and for each node \(s=\langle\mathcal{B}, T, l, u, \alpha, R\rangle\) appearing in \( D_{i}\) (except
for the distinguished nodes SAT and UNSAT), the following properties hold:

(i) an assignment satisfies \(T_{0}\) if and only if it satisfies \(T ;\)and

(ii) the assignment  \(\alpha\) satisfies \(T\) (i.e., \(\alpha\) satisfies all equations in \(T\)). \cite{katz2017reluplex}

\begin{lemma}
Let \(\mathcal{D}\) denote a derivation starting from a derivation tree \(D_{0}\) with
a single node \(s_{0}=\left\langle\mathcal{B}_{0}, T_{0}, l_{0}, u_{0}, \alpha_{0}, R_{0}\right\rangle .\) If there exists an assignment \(\alpha^{*}\) (not
\(\left.\text { necessarily } \alpha_{0}\right)\) such that \(\alpha^{*}\) satisfies \(T_{0}\) and \(l_{0}\left(x_{i}\right) \leq \alpha^{*}\left(x_{i}\right) \leq u_{0}\left(x_{i}\right)\) for all
i, then for each derivation tree \(D_{i}\) appearing in \(\mathcal{D}\) at least one of these two properties holds:

(i) \(D_{i}\) has a SAT leaf.

(ii) \(D_{i}\) has a leaf \(s=\langle\mathcal{B}, T, l, u, \alpha, R\rangle\) (that is not a distinguished node SAT or
UNSAT) such that \( l\left(x_{i}\right) \leq \alpha^{*}\left(x_{i}\right) \leq u\left(x_{i}\right)\) for all \(i .\) \cite{katz2017reluplex}

\end{lemma}

\begin{lemma}

Let \(\mathcal{D}\) denote a derivation starting from a derivation tree \(D_{0}\) with
a single node \(s_{0}=\left\langle\mathcal{B}_{0}, T_{0}, l_{0}, u_{0}, \alpha_{0}, R_{0}\right\rangle .\) Then, for every derivation tree \( D_{i}\)
appearing in \(\mathcal{D},\) and for each node \(s=\langle\mathcal{B}, T, l, u, \alpha, R\rangle\) appearing in \( D_{i}\) (except
for the distinguished nodes SAT and UNSAT), the following properties hold:

(i) \(R=R_{0} ;\) and

(ii) \(l\left(x_{i}\right) \geq l_{0}\left(x_{i}\right)\) and \(u\left(x_{i}\right) \leq u_{0}\left(x_{i}\right)\) for all \(i .\) \cite{katz2017reluplex}

\end{lemma}

\end{lemma}

\subsection{Proof of soundness of Leaky-Reluplex}

The soundness of Leaky-Reluplex algorithm: if the algorithm is terminated in SAT state, the verification property must be satisfied;  If the algorithm terminates in the UNSAT state, the verification property must be unsatisfiable.

Proof:  if the algorithm is terminated in SAT state,  indicating  that  the  derivation process \(P\) of   property  \(\phi\)  is  a  witness,  there  is  a  SAT  node  on  the last  derivation  tree  \(D\)  in \(P\). Suppose  the  initial  node  on  the  initial derivation  tree  \(D_{0}\)  is  \(s_{0}=\left\langle\mathcal{B}_{0}, T_{0}, l_{0}, u_{0}, \alpha_{0}, R_{0}\right\rangle  \),  and  the  previous  node  of
the  SAT  node  is  \(s=\langle\mathcal{B}, T, l, u, \alpha, R\rangle\) (using the \(L-Relusuccess\) rule on \(s\) will generate a sat node). According to Lemma 1 \cite{katz2017reluplex}, it can be seen that \(\alpha\) satisfies \(T_{0}\), and the application condition of \(L-Relusuccess\)  shows  that the assignment  of   \(s\)  and the upper and lower bounds satisfy the  relationship:  \(l\left(x_{j}\right) \leq \alpha\left(x_{j}\right) \leq u\left(x_{j}\right)\),  according  to    property  2  of  Lemma  3 \cite{katz2017reluplex},  can  be  derived:  \(l_{0}\left(x_{j}\right) \leq \alpha\left(x_{j}\right) \leq u_{0}\left(x_{j}\right)\),  so  \(\alpha\)  satisfies  all  linear  inequalities  in  \(\phi\). It  can be  seen  from  the  operating  conditions  of  \(L-Relusuccess\)  that   \(\alpha\)  satisfies  all  ReLU  constraints  \(R\)  in  \(s\).  According  to    property 1  of  Lemma  3 \cite{katz2017reluplex},  \(\alpha\)  can  also  be  obtained:  \(\alpha\)  also  satisfies  all  ReLU constraints  \(R_{0}\)  in  \(s_{0}\),  and  \(R_{0}\)  comes  from  \(\phi\),  so  It  is  concluded  that  \(\alpha\) satisfies   all   the   constraints   in   \(\phi\),   proving   that   \(\phi\)   is   indeed satisfiable  in  the  SAT  state.

If the algorithm terminated in the UNSAT state, then \(\phi\) must be unsatisfiable. Because according to Lemma 2 \cite{katz2017reluplex}, if \(\phi\) is  satisfiable, then there must be an assignment \(\alpha^{*}\) that satisfies both \(T_{0}\) and the initial upper and lower bounds. At this point, any node \(s\)  that  appears in its derivation process is not a sat node. It is the intermediate node that meets certain requirements in the upper and lower bounds, not the unsat node.Therefore, the reverse push is available. When an UNSAT node occurs, \(\phi\) must be unsatisfiable.

\subsection{Proof of completeness of Leaky-Reluplex}

Similar to Reluplex \cite{katz2017reluplex}, by using a strategy for fixing out-of-bounds violations, and by splitting on a Leaky ReLU pair whenever the \(L-U p d a t e_{b 1}\), \(L-U p d a t e_{f}\), or \(L-Relusuccess\) rules are applied to it more some fixed number of times, termination is guaranteed.

The completeness of  Leaky-Reluplex algorithm: After the normal termination of the algorithm, the termination status must be SAT or UNSAT, and there is no third case.

Proof:  In  Leaky-Reluplex,  if  you  continue  to  use  the  \(ReluSplit\) rule to decompose Leaky ReLU constraint, when all Leaky ReLU constraints are decomposed, then each leaf node \(s\) on the derivation tree using  the  \(Pivot_{1}\),  \(Pivot_{2}\),  \(Update\),  \(Failure\) rules \cite{katz2017reluplex} of  the  Simplex  module and  the  new  \(L-Relusuccess\)  rule  in  the  Leaky-Reluplex  algorithm to  derive  the  solution,  it  is  guaranteed  to  reach  the  SAT
    or  UNSAT state   in   a   limited   number   of   steps. Because   when   the   Leaky   ReLU constraint  in  the  problem  is  decomposed,  all  the  remaining  problems are   pure   linear   constraints,   which   can   be   solved   directly   with Simplex. The   completeness    of    the    Simplex    algorithm    has    been proved \cite{katz2017reluplex}.   Like   the   Reluplex,   the   Leaky-Reluplex   is   based   on   the Simplex   algorithm.  Even   if   the   Success   rule   in   the   Simplex   is replaced   by  the  \(L-Relusuccess\)  rule,   the   completeness   of   the algorithm    is    not   affected.   Therefore,   based   on   the   Simplex algorithm,  the  Leaky-Reluplex  algorithm  is  also  complete.

\end{document}